\documentclass[aip,reprint,superscriptaddress,noeprint]{revtex4-1}
\usepackage{graphicx}
\usepackage{amsmath,amssymb,bm}
\usepackage{booktabs,multirow,dcolumn}
\usepackage[svgnames]{xcolor}
\usepackage[normalem]{ulem}
\usepackage{verbatim}
\usepackage{microtype}
\usepackage[colorlinks=true,linkcolor=blue,citecolor=blue,urlcolor=blue]{hyperref}

\newcounter{aqctr}
\newenvironment{author-query}
{\refstepcounter{aqctr}\par\vspace{\baselineskip}\noindent
\color{red}\textbf{Query/Comment AQ \arabic{aqctr}.}}
{\par\vspace{\baselineskip}\normalcolor}

\begin{document}

\title{Mitigating Laser-Plasma Instabilities in Two-Color Light via Shared Langmuir Wave Decay and Cascaded Two-Ion Decay}



\newcommand{\affPKUPhysics}{%
	State Key Laboratory of Nuclear Physics and Technology, and Key Laboratory of HEDP of the Ministry of Education, CAPT, School of Physics, Peking University, \mbox{Beijing 100871, China}}

\newcommand{\affIAPCM}{%
	Institute of Applied Physics and Computational Mathematics, \mbox{Beijing 100094, China}}

\newcommand{\affITPCAS}{%
	Institute of Theoretical Physics, Chinese Academy of Sciences, \mbox{Beijing 100190, China}}

\newcommand{\affBUPT}{%
	School of Physical Science and Technology, Beijing University of Posts and Telecommunications, \mbox{Beijing 100876, China}}

\newcommand{\affAUST}{%
	School of Electrical and Information Engineering, Anhui University of Science and Technology, \mbox{Huainan 232001, China}}

\newcommand{\affGSCAEP}{%
	Graduate School of China Academy of Engineering Physics, \mbox{Beijing 100193, China}}

\newcommand{\affPKUEngineering}{%
	HEDPS, Center for Applied Physics and Technology, and College of Engineering, Peking University, \mbox{Beijing 100871, China}}

\newcommand{\affBLAIC}{%
	Beijing Laser Acceleration Innovation Center, \mbox{Beijing 101400, China}}

\author{D. J. Liu}
\affiliation{\affPKUPhysics}

\author{Qing Wang}
\affiliation{\affIAPCM}

\author{Z. Gong}
\thanks{Author to whom correspondence should be addressed:
	zgong92@itp.ac.cn, liuzj@iapcm.ac.cn, x.yan@pku.edu.cn.}
\affiliation{\affITPCAS}

\author{Q. S. Feng}
\affiliation{\affBUPT}

\author{Y. Chen}
\affiliation{\affAUST}

\author{X. X. Li}
\affiliation{\affGSCAEP}

\author{S. Y. Lv}
\affiliation{\affIAPCM}

\author{Z. M. Huang}
\affiliation{\affIAPCM}

\author{Z. J. Chen}
\affiliation{\affPKUEngineering}

\author{Z. Y. Xu}
\affiliation{\affIAPCM}

\author{G. Q. Qiu}
\affiliation{\affPKUPhysics}

\author{D. C. Cai}
\affiliation{\affPKUPhysics}

\author{Qiang Wang}
\affiliation{\affIAPCM}

\author{Z. J. Liu}
\thanks{Author to whom correspondence should be addressed:
	zgong92@itp.ac.cn, liuzj@iapcm.ac.cn, x.yan@pku.edu.cn.}
\affiliation{\affIAPCM}
\affiliation{\affPKUEngineering}

\author{L. H. Cao}
\affiliation{\affIAPCM}
\affiliation{\affPKUEngineering}

\author{C. Y. Zheng}
\affiliation{\affIAPCM}
\affiliation{\affPKUEngineering}

\author{X. Q. Yan}
\thanks{Author to whom correspondence should be addressed:
	zgong92@itp.ac.cn, liuzj@iapcm.ac.cn, x.yan@pku.edu.cn.}
\affiliation{\affPKUPhysics}
\affiliation{\affBLAIC}
\begin{abstract}

Effective control of laser--plasma instabilities is essential for high-gain laser fusion.
Using Vlasov--Maxwell simulations of a low-density plasma, we identify two novel nonlinear cross-channel coupling mechanisms—shared Langmuir decay instability (LDI) and cascaded two-ion decay (TID)—that enable the simultaneous suppression of stimulated Brillouin scattering (SBS) and forward stimulated Raman scattering (F-SRS) with a two-color driver combining 351-nm and 527-nm light. In shared LDI, the electron plasma waves driven by F-SRS in the two wavelength channels have nearly identical frequencies and wavenumbers, causing them to participate in a common LDI cascade. The faster-growing 527-nm channel undergoes LDI first, and its daughter waves subsequently seed the premature decay and saturation of the 351-nm channel during its linear-growth phase. In cascaded TID, the ion-acoustic wave driven by the 527-nm beam seeds the two-ion decay of the ion-acoustic wave driven by the 351-nm beam; the resulting daughter wave triggers further decay, depleting the SBS-driven waves in both channels. When the 527-nm component carries approximately 25\% of the total laser energy, the total reflectivity reaches a minimum, approximately 55\% lower than that obtained with a pure 351-nm driver at the same total laser energy. 
The forward-going hot electrons with kinetic energies exceeding 30 keV and 100 keV carry peak energy fluxes of only $\sim10^{-8}$ and $\sim10^{-9}$ of the incident laser intensity, respectively, with full widths at half maximum below 10 ps, indicating negligible hot-electron preheat.
These results establish large-frequency-separation two-color irradiation as a robust and scalable strategy for laser-plasma instability control in future high-gain inertial confinement fusion.

\end{abstract}

\maketitle

\section{Introduction}
\label{Sec:Introduction}
\begin{figure*}[tp]
	\centering
	\includegraphics[width=1.4\columnwidth]{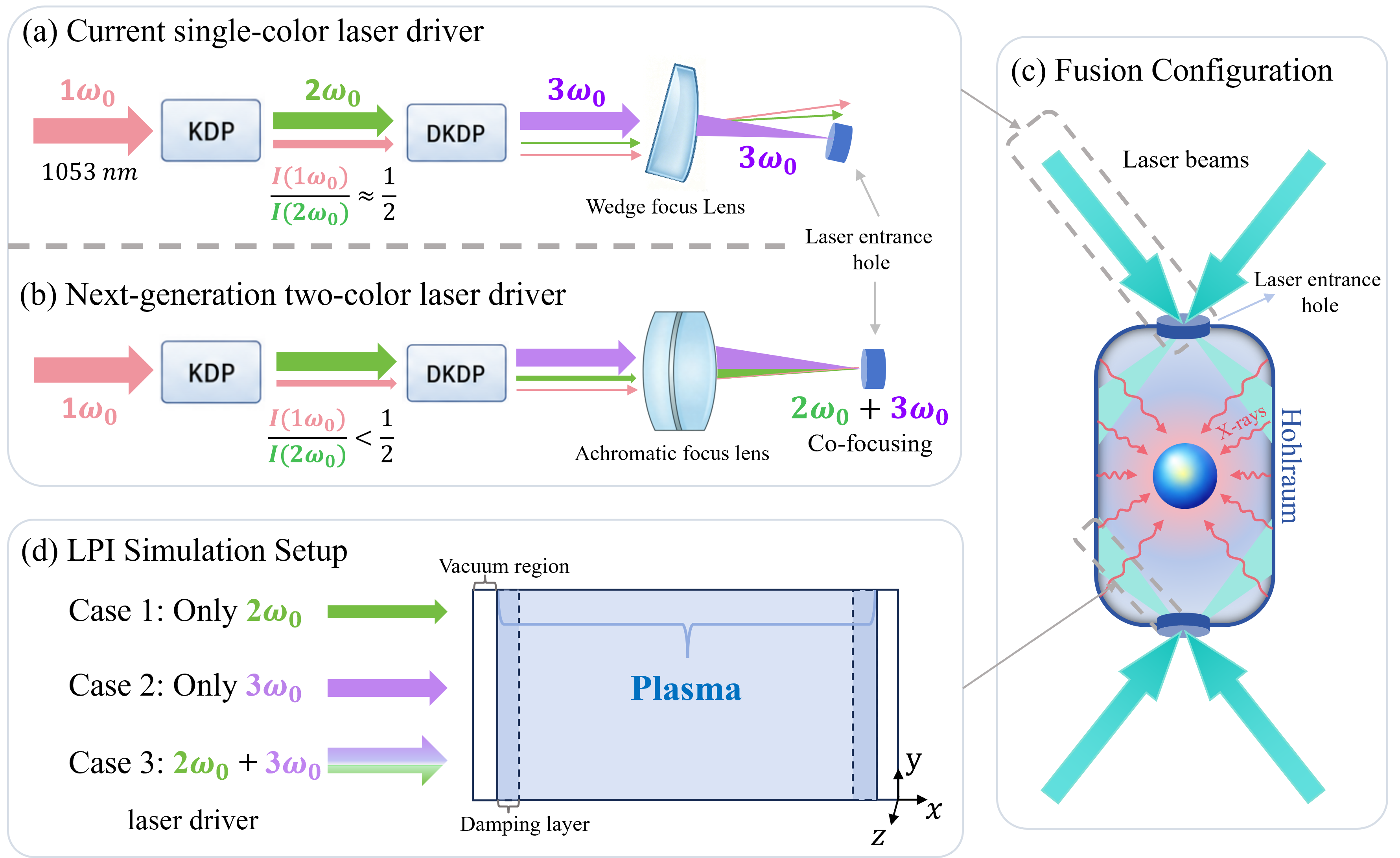}
	\caption{(a) The schematic of current single-color laser driver. The fundamental $1\omega_0$ beam is frequency-converted to $3\omega_0$ through potassium dihydrogen phosphate (KDP) and potassium di-deuterium phosphate (DKDP) crystals. A wedge lens removes the residual
		unconverted light by chromatic dispersion, delivering pure $3\omega_0$ to the target. (b) The schematic of proposed two-color driver for future fusion facilities. The first frequency-conversion stage is tuned to produce a controlled, large $2\omega_0$
		fraction; a second stage converts part of this $2\omega_0$ to $3\omega_0$, leaving a substantial $2\omega_0$
		remainder. The two colors are then co-focused by an achromatic lens and injected together into the laser entrance
		hole. 
		(c) The configuration of indirect-laser-driven inertial confinement fusion: two-color laser beams enter the hohlraum through laser entrance holes and
		irradiate the inner wall, generating an X-ray drive. (d) The LPI Simulation setup comparing three pump cases: Case~1,
		single $2\omega_0$ laser; Case~2, single $3\omega_0$ laser; Case~3, synchronized co-propagating
		$2\omega_0+3\omega_0$ two-color laser. The $2\omega_0$ and $3\omega_0$ lasers are linearly polarized along the $y$-axis and $z$-axis, respectively. For the two-color case, both laser components retain the same frequency,	intensity, and polarization as their single-color counterparts, enabling a direct comparison of the two-color	coupling effect. The domain consists of vacuum regions, a central plasma slab, and absorbing damping layers at the boundaries.
	}
	\label{fig:Schematic_Diagram}
\end{figure*}

Laser-driven inertial confinement fusion (ICF), first proposed as a route to fusion energy~\cite{nuckolls_N_1972a,Lindl_1995_pop,Betti_2016_NP}, has recently achieved a major experimental milestone. In 2021, the National Ignition Facility fulfilled the physical criteria for ignition~\cite{NIF_210808_1,NIF_210808_3,NIF_210808_2}, and subsequent experiments demonstrated target energy gain exceeding unity~\cite{ignition1,ignition2}.
Ignition was subsequently repeated in approximately ten follow-up shots. Nevertheless, the highest target gain achieved to date,  \(G_{\mathrm{target}}\approx4\), remains far below that required for practical inertial fusion energy~\cite{Trickey_2024_pop}. Closing this gap will require higher drive energy, which also intensify laser--plasma instabilities (LPI)~~\cite{CSLiu_1972,Rosenbluth_1973_LPI,Drake_1974_LPI,Forslund_1975, Kruer2019book,Michel_2023_book}.
Among the various LPI processes, stimulated Brillouin scattering (SBS)~\cite{Berger_2015_PRL,Capdessus_2025_PRL,Lv_2026_NF} and stimulated Raman scattering (SRS)~\cite{Brunner_2004_PRL,Michel_2010_PRL,Hao_2012_CSB} are particularly detrimental. SBS is the decay of an incident laser into a scattered-light wave and an ion-acoustic wave (IAW)~\cite{Riconda_2005_PRL,Chapman_2017_PRL,Deji_Liu_2022_PPCF,Deji_Liu_2023_PRE}, whereas SRS produces a scattered-light wave, propagating either forward or backward, and an electron-plasma wave (EPW)~\cite{Kruer_1969_PRL,Dodin_2013_PRL,YGChen_2026_PRE,Wang_2026_MRE}. Both processes divert laser energy and reduce laser-target coupling. SRS can additionally generate hot electrons~\cite{Batani_NF_2019,Cristoforetti2023,Z_Liu_NF_2023,Pan2025,Takagi_2026_PRR,Gong_2026_PRE,MengKy_2026_MRE,YaoC_2026_MRE,Nakatsuji_Chiharu_PRE_2026} that preheat the fuel and compromise implosion performance. Controlling these instabilities is therefore essential for achieving high-gain fusion.



Over several decades, advances in laser technology~\cite{Craxton_1980_OC} and improved understanding of LPI have continuously reshaped ICF driver design~\cite{Rosen_2024_pop,Lindl_2026_pop_1,Lindl_2026_pop_2}.
Early facilities, including Shiva, used fundamental-frequency Nd lasers ($1\omega_0$, $1.06~\mu\mathrm{m}$). Under these conditions, LPI-induced scattering and hot-electron generation diverted a substantial fraction of the incident energy, leaving insufficient X-ray drive for fuel compression.
Moving to shorter wavelengths generally suppresses LPI~\cite{Garban_Labaune_1982_PRL,Depierreux_PRL_2009}. However, further wavelength conversion into the deep-ultraviolet regime, exemplified by frequency-quadrupled light ($4\omega_0$, $263~\mathrm{nm}$) on Novette, greatly increases the risk of optical damage.
This trade-off led to the adoption of frequency-tripled light ($3\omega_0$, $351~\mathrm{nm}$) as the driver for modern large-scale ICF facilities, including NIF~\cite{NIF_review_2014}, OMEGA~\cite{OMEGA_1997_OC}, LMJ~\cite{LMJ_NF_2019}, and China's Shenguang series~\cite{Gong_2026_MRE}, as illustrated in Fig.~\ref{fig:Schematic_Diagram}(a).



The $\sim 2~\mathrm{MJ}$ of $3\omega_0$ light delivered by NIF corresponds to a fluence of $\sim 9~\mathrm{J/cm^2}$, more than twice the damage threshold of $3\omega_0$ optics ($\sim 4~\mathrm{J/cm^2}$). NIF tolerates this fluence only through an optics recycle loop~\cite{Spaeth_FST_2016}: damaged components are periodically replaced, keeping the facility in a sub-healthy but viable state. Further increases in drive energy---and hence in fusion gain---will therefore require alternative  driver schemes that are intrinsically safer.
Frequency-doubled light ($2\omega_0$, $527~\mathrm{nm}$) provides a complementary option. Its longer wavelength is expected to enhance LPI, but the optical-damage threshold of fused silica at $2\omega_0$ ($\sim 15~\mathrm{J/cm^2}$) exceeds that at $3\omega_0$ by more than a factor of two~\cite{Lan_2017_pop,Chambonneau_2018_OE}.
In addition, compared with frequency tripling, frequency doubling requires only one conversion stage and can increase overall laser conversion efficiency by more than 10\%~\cite{pfalzner_2006_book}.
These complementary properties motivate a large-frequency-separation two-color driver that combines a controlled  fraction of $2\omega_0$ light with $3\omega_0$ light for next-generation ICF [Fig.~\ref{fig:Schematic_Diagram}(b)].
In principle, this configuration could increase the maximum deliverable energy relative to a pure-$3\omega_0$ system. 
Linear theory, however, predicts the reverse for LPI: the growth rate of primary LPI scales as $\gamma \propto I\lambda^2$, where $I$ and $\lambda$ are the laser intensity and wavelength, respectively~\cite{Kruer2019book,Michel_2023_book}.
Replacing part of the shorter-wavelength $3\omega_0$ light with $2\omega_0$ light should therefore strengthen LPI. 
But, LPI is intrinsically nonlinear, and two-color irradiation with a large frequency separation can introduce cross-frequency coupling channels that are absent under monochromatic drive. 
The central question is whether these nonlinear couplings can overcome the adverse wavelength scaling and reduce the total LPI below that of a monochromatic $3\omega_0$ driver at the same total intensity.

\begin{figure*}[tp]
	\centering
	\includegraphics[width=0.8\textwidth]{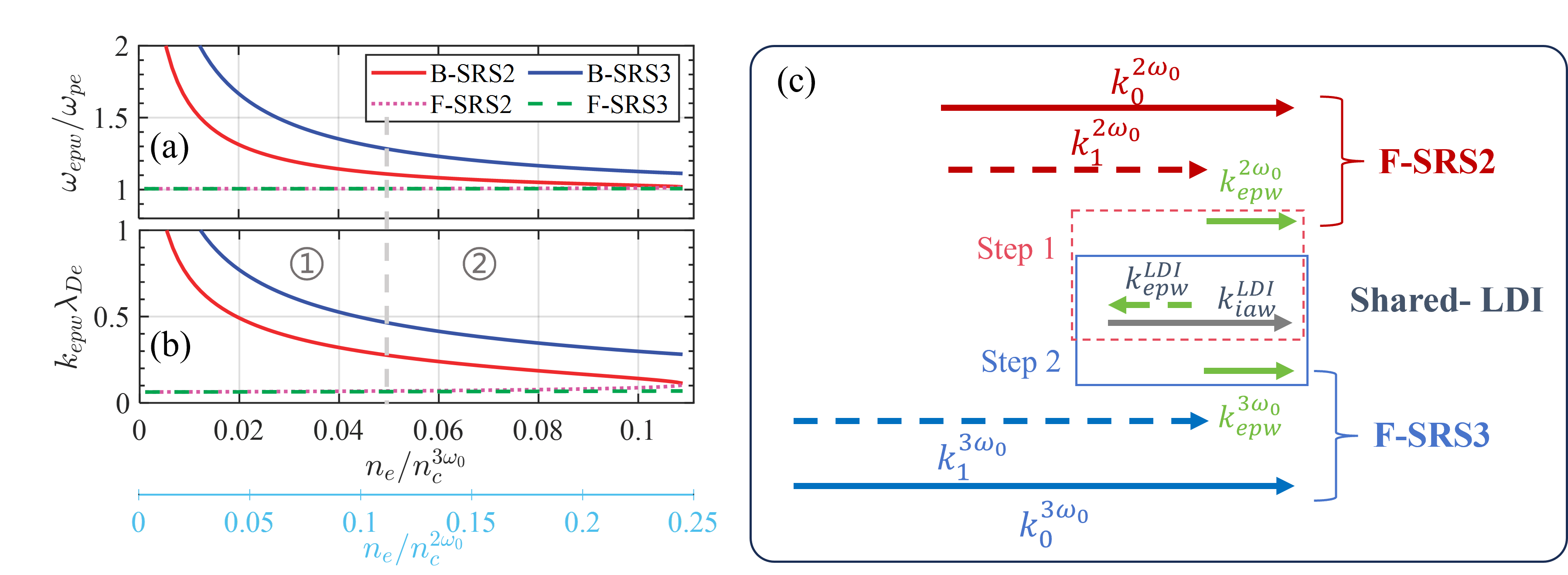}
	\caption{(a)~EPW frequency and (b)~EPW wavenumber for forward stimulated Raman scattering (F-SRS) and backward stimulated Raman scattering (B-SRS) driven by the $2\omega_0$ and $3\omega_0$ lasers as a function of plasma density. In the low-density region $n_e/n_c^{3\omega_0} \lesssim 0.05$, the EPWs associated with backward SRS of both the $2\omega_0$ and $3\omega_0$ lasers have $k\lambda_{De}>0.3$ and are strongly Landau-damped, making them difficult to excite. The frequencies and wavenumbers of the EPWs for F-SRS2 and F-SRS3 are extremely close over the density range $n_e<0.25n_c^{2\omega_0}$: $\omega_{\mathrm{epw}}^{2\omega_0}\approx\omega_{\mathrm{epw}}^{3\omega_0}\approx\omega_{\mathrm{pe}}$, $k_{\mathrm{epw,F}}^{2\omega_0}\lambda_{De}\approx k_{\mathrm{epw,F}}^{3\omega_0}\lambda_{De} \approx 0.065 \ll 1$, so the two EPWs can share the secondary LDI process. (c)~Schematic of the shared LDI process. Because F-SRS2 has a higher growth rate, its EPW reaches large amplitude first and undergoes LDI, producing a daughter EPW and an IAW. These daughter waves then seed the LDI of the EPW associated with F-SRS3, causing it to dissipate energy during its linear growth stage and thereby strongly suppressing the development of F-SRS3.}
	\label{fig:chap6_CoupingMechanism}
\end{figure*}

Multi-color laser drivers have been extensively investigated as a means of controlling LPI~\cite{Zhaoyao_2017_pop,Follett_2018_PRL,Guo_MRE_2023,Froula_2025_pop}. 
Broadband light can effectively suppress low-frequency processes such as SBS, but is generally less effective against high-frequency processes such as SRS unless very large bandwidths are used; in some regimes, it can even enhance hot-electron generation~\cite{OMEGA_2023_PRL,Kumwu2024_PRL,Blackman_2024_PRE,Kanstein_2025_PPCF,Kang_2025_NF,Ai_hong_MRE_2026}.
Most of these studies have considered only small frequency separations ($\Delta\omega/\omega < 10\%$), where coupling is mediated by direct laser beat-wave interaction. Their conclusions therefore do not necessarily extend to the large-frequency-separation regime considered here. 
Recent studies have shown that LPI driven by large-frequency-separation two-color light can couple through modulation of the plasma conditions~\cite{ZJLiu_2017_pop,Deji_Liu_2026_NF} or through wave-mediated
processes~\cite{Feng_2020_NF,Deji_Liu_2024_NF}. These couplings can reduce the total scattered energy below that of a pure-$3\omega_0$ driver at the same total laser energy.
However, previous studies have focused on backscattering, in which the scattered light propagates opposite to the incident laser, and have not addressed forward-scattering processes. 

In contemporary indirect-drive, low-gas-fill designs~\cite{Le_Pape_PRL_2014,Berzal_PRL_2015}, hohlraum plasmas contain extended low-density regions ($n_e/n_c^{3\omega_0} < 0.05$). Under these conditions, backward SRS is strongly Landau-damped ($k\lambda_{De} > 0.3$), making forward SRS (F-SRS) the dominant instability.
Here, $n_e$, $n_c^{3\omega_0}$, $k$, and $\lambda_{De}$ denote the electron density, the
critical density for $3\omega_0$ light, the EPW wavenumber, and the electron Debye length, respectively. 
The EPWs driven by F-SRS lie in the fluid regime ($k\lambda_{De}\ll0.3$) and can undergo Langmuir decay instability (LDI)~\cite{Depierreux_2002_PRL,Feng_2022_PRE,LiYongxin_MRE_2026}, in which a large-amplitude EPW decays into a daughter EPW and an IAW. Successive decay events can form an LDI cascade that generates hot electrons.
We previously investigated two-ion decay (TID), in which a large-amplitude IAW decays into two daughter IAWs~\cite{Bandulet_TID_experiment_2004,Niemann_TID_experiment_2004,Deji_Liu_2022_PPCF,Deji_Liu_2023_PRE}, and showed that it can mediate coupling between two-color
components~\cite{Deji_Liu_2024_NF,Deji_Liu_2026_NF}. Those studies, however, were limited to a pure-SBS regime without SRS and considered only first-order TID, i.e., a single decay step rather than the multi-step cascade explored here.
It therefore remains unclear whether  F-SRS-driven EPWs of the two color components can couple through LDI, whether the resulting IAW seeds can initiate cascaded TID, and how these processes jointly affect hot-electron generation and the IAW spectrum in low-density plasmas.

Here, we use Vlasov--Maxwell simulations of a low-density hydrogen plasma to compare monochromatic and two-color irradiation. We identify two nonlinear coupling mechanisms that jointly reduce the total LPI level by suppressing forward SRS and SBS, respectively. 
The first mechanism, shared Langmuir decay instability (shared LDI), arises because the EPWs driven by F-SRS in the two channels have nearly identical frequencies and wavenumbers. The faster-growing $2\omega_0$-driven EPW undergoes LDI first, and its daughter waves seed the decay of the $3\omega_0$-driven EPW. 
This interaction causes premature saturation of the latter, suppressing F-SRS in the $3\omega_0$ channel and limiting the associated hot-electron production.
The second mechanism, cascaded two-ion decay (cascaded TID), begins when the IAW driven by the $527\;\mathrm{nm}$ beam seeds TID of the IAW driven by the $351\;\mathrm{nm}$ beam. The resulting daughter IAW then initiates further decay, producing a cascade that depletes both parent IAWs and reduces SBS in both laser components. 
At the optimal $2\omega_0$ fraction of $\sim 25\%$ of the total energy, these mechanisms combine to lower the total reflectivity by approximately 55\% relative to a pure-$3\omega_0$ driver at the same total intensity, suppress F-SRS in  the $3\omega_0$ channel during its linear-growth stage, and produce negligible hot-electron population.

\section{Mechanism and Simulation Setup}
\subsection{Shared LDI coupling mechanism}
\label{Sec:mechanism}
For brevity, waves and instabilities driven by the $2\omega_0$ and $3\omega_0$ lasers are denoted throughout this paper by the suffixes ``2'' and ``3'' , respectively (e.g., IAW2, SBS2, F-SRS2, IAW3, SBS3, F-SRS3).
The frequencies and wavenumbers of the waves in SRS satisfy the Manley-Rowe relation and the
corresponding dispersion relations \cite{Kruer2019book,Michel_2023_book}:
\begin{equation}
  \begin{aligned}
    \omega_0^j &= \omega_1^j + \omega_{\mathrm{epw}}^j,\\
    k_0^j &= k_1^j + k_{\mathrm{epw}}^j,\\
    ({\omega_{0,1}^j})^2 &= \omega_{\mathrm{pe}}^2 + c^2 ({k_{0,1}^j})^2,\\
    (\omega_{\mathrm{epw}}^j)^2 &= \omega_{\mathrm{pe}}^2 + 3v_{te}^2 ({k_{epw}^j})^2,
  \end{aligned}
  \label{eq:1}
\end{equation}
where $\omega_0^j$, $\omega_1^j$, and $\omega_{\mathrm{epw}}^j$ denote the frequencies of the pump laser, scattered
light, and EPW, and $k_0^j$, $k_1^j$, $k_{\mathrm{epw}}^j$ the corresponding wavenumbers, where the superscript $j =
2\omega_0, 3\omega_0$ labels the two drive lasers. 
Since the electron thermal velocity is far smaller than light speed ($v_{\mathrm{te}} = \sqrt{T_e / m_e} \ll c$) and the  EPW wavenumber of forward-SRS ($|k_{\mathrm{epw,F}}| = |k_0| -
|k_1|$) is small, the thermal correction in the EPW dispersion relation is negligible, and the EPW frequency reduces to
the plasma frequency, $\omega_{\mathrm{epw}}^j \approx \omega_{\mathrm{pe}} = \sqrt{n_e e^2 / m_e \varepsilon_0}$.

The dependence of the EPW frequency and wavenumber on plasma density can be obtained by solving Eq.~(\ref{eq:1})
numerically, as shown in Figs.~\ref{fig:chap6_CoupingMechanism}(a) and (b). 
In the low-density region $n_e/n_c^{3\omega_0} \lesssim 0.05$, the EPWs associated with backward SRS of both the $2\omega_0$ and $3\omega_0$ lasers have $k_{epw}^{j}\lambda_{De}>0.3$ and are strongly Landau-damped, making them difficult to excite. 
For forward scattering, $k\lambda_{\mathrm{De}} \ll 1$, so Landau damping is weak and the EPW lies in the fluid regime, where it can readily undergo LDI, a secondary decay of the primary EPW into a daughter EPW and an IAW. 
The daughter IAW produced by LDI may then seed the TID of the SBS-driven IAWs, a process in
which a large-amplitude IAW decays into two daughter IAWs of longer wavelength, as discussed in Section~\ref{Sec:wavenumber}.
The EPWs driven by forward SRS of the
$2\omega_0$ and $3\omega_0$ lasers have nearly identical frequencies and wavenumbers,
$\omega_{\mathrm{epw,F}}^{2\omega_0} \approx \omega_{\mathrm{epw,F}}^{3\omega_0} \approx \omega_{\mathrm{pe}}$ and
$k_{\mathrm{epw,F}}^{2\omega_0} \lambda_{\mathrm{De}} \approx k_{\mathrm{epw,F}}^{3\omega_0} \lambda_{\mathrm{De}}
\approx 0.065 \ll 1$.  The two EPWs can therefore share a common LDI cascade in the two-color configuration, as illustrated schematically in Fig.~\ref{fig:chap6_CoupingMechanism}(c).
Specifically, the EPW that grows first (typically the EPW driven by $2\omega_0$) undergoes LDI, and its daughter waves
seed the premature saturation of the later-growing EPW during its linear growth stage, strongly suppressing its
forward SRS and the associated hot-electron production.
Furthermore, Figs.~\ref{fig:chap6_CoupingMechanism}(a) and (b) show that the EPW frequencies and wavenumbers of F-SRS2 and F-SRS3 remain very close across the entire density range where F-SRS2 can occur, i.e., $n_e < 0.25n_\mathrm{c}^{2\omega_0}$. Here $n_\mathrm{c}^{2\omega_0} = n_e (\omega_0^{2\omega_0})^2/\omega_{pe}^2$ is the
 critical density for the $2\omega_0$ laser. This close agreement indicates that the shared-LDI mechanism can operate across a broad density region.


\subsection{Simulation setup}
\label{Sec:simulation}

We use the relativistic version~\cite{WangQ_2018_pop} of the Vlasov--Maxwell code VLAMA~\cite{VLAMA,Deji_Liu_2023_PRE,Deji_Liu_2024_NF,Deji_Liu_2026_NF} to investigate the nonlinear LPI coupling mechanisms of large-frequency-separation two-color light composed of $2\omega_0$ and $3\omega_0$. To isolate the coupling mechanisms, each set of simulations comprises three comparison sub-cases: Only $2\omega_0$ incident, Only $3\omega_0$ incident, and $2\omega_0$ and $3\omega_0$ co-incident into a low-density uniform hydrogen plasma, as shown in Fig.~\ref{fig:Schematic_Diagram}(d).
The three cases are labeled ``Only $2\omega_0$'', ``Only $3\omega_0$'', and ``$2\omega_0$+$3\omega_0$'' throughout the text and figure legends. In the simulations, a strong pump light is incident from the left boundary and a weak seed laser, with intensity $1\times10^{-4}$ times that of the pump and a frequency set to the difference between the incident light frequency and the IAW frequency (given by the kinetic dispersion relation~\cite{Deji_Liu_2023_PRE}), is incident from the right boundary. In all cases, the electric field polarization of the $2\omega_0$ light is along the $y$ axis and that of the $3\omega_0$ light is along the $z$ axis; the seed light polarization matches that of the corresponding pump. In the ``$2\omega_0$+$3\omega_0$'' case, the $2\omega_0$ laser intensity $I_0^{2\omega_0}$ and the $3\omega_0$ laser intensity $I_0^{3\omega_0}$ are each identical to their respective values in the ``Only $2\omega_0$'' and ``Only $3\omega_0$'' cases.
The total two-color intensity $I_0^{\mathrm{total}} \equiv I_0^{2\omega_0}+I_0^{3\omega_0}=1.5\times 10^{15} \;\mathrm{W/cm^2}$ is kept constant.
In different cases, the $2\omega_0$ intensity fraction $I_0^{2\omega_0}/I_0^{\mathrm{total}}$ ranges from $0$ to $1$.

The total simulation domain spans $L = 1440\lambda_0^{3\omega_0}$. On each side, a $L_v = 30\lambda_0^{3\omega_0}$ vacuum layer is followed by a $30\lambda_0^{3\omega_0}$ Krook collision layer~\cite{WangQ_2018_pop}, where the Krook damping rate is approximately twice the plasma frequency. The interior uniform plasma extends for $L_p = 1380\lambda_0^{3\omega_0} \sim 490\;\mu\mathrm{m}$ at an
 electron density $n_{e0}/n_c^{3\omega_0}=0.038$, with smooth density ramps at both boundaries described by
$
  \frac{n_e(x)}{n_{e0}}
  = \frac{1}{2}\left[
  \tanh\left( r\left( \frac{x}{L_v} - 1 \right) \right)
  - \tanh\left( r\left( \frac{x - L_p}{L_v} - 1 \right) \right)
  \right],
  \label{eq:ne_profile}
$
where $r=10$ controls the ramp steepness.
The plasma is hydrogen ($Z=1$, $m_i=1836\,m_e$), with initial electron temperature $T_{e0}=2\;\mathrm{keV}$ and ion temperature $T_{i0}=0.25\;\mathrm{keV}$. The ion and electron momentum-space ranges are $P_x/m_i c \in [-0.00413, 0.00413]$ and $P_x/m_e c \in [-1, 1]$, discretized with $N_v = 2\times512+1$ grid points. The spatial resolution is $\Delta x = 0.1\,c/\omega_0$ and the time step is $\Delta t =
 0.1/\omega_0$. With $N_t = 1\times10^6$ time steps, the total duration is $T_{\mathrm{end}} = 1.6\times10^4\,T_0 = 56\;\mathrm{ps}$, where $T_0 = 2\pi/\omega_0 = 3.51\;\mathrm{fs}$ is the period of the fundamental laser ($1\omega_0$).

\begin{figure*}[tp]
	\centering
	\includegraphics[width=0.8\textwidth]{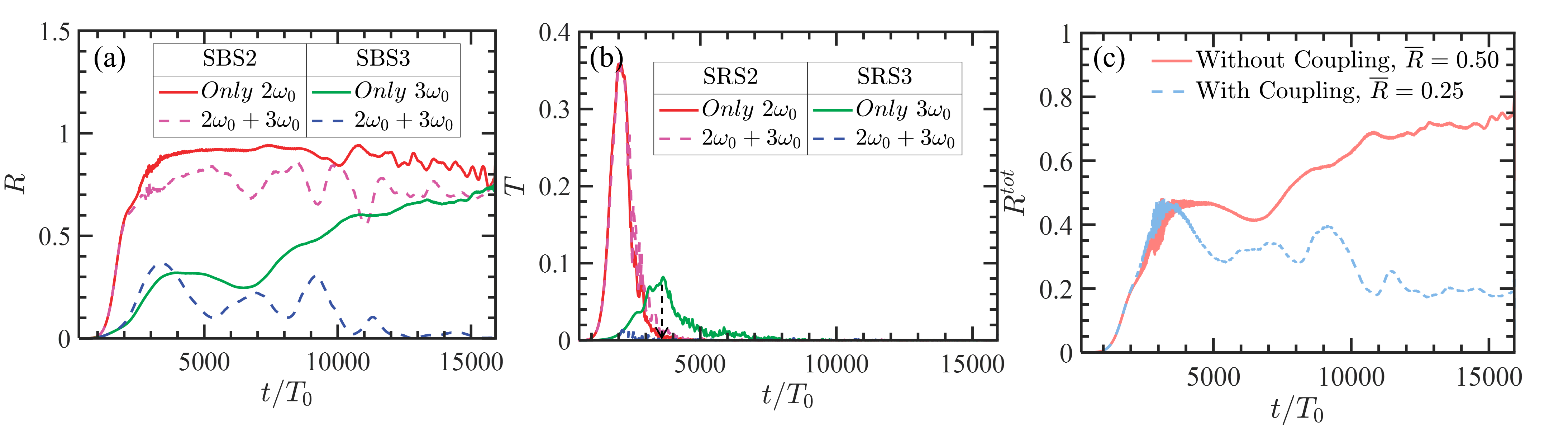}
	\caption{Time evolution of (a)~SBS reflectivity, (b)~F-SRS transmissivity, and (c)~total reflectivity for the three comparison cases.
		In the two-color case, the time-averaged SBS2 reflectivity ($0.66$) is slightly lower than that of the Only $2\omega_0$ case ($0.78$), while the SBS3 reflectivity ($0.12$) is drastically lower than that of the Only $3\omega_0$ case ($0.40$).
		The F-SRS2 transmissivity in the two-color case is close to that of the Only $2\omega_0$ case. The shared LDI mechanism causes the F-SRS3 transmissivity in the two-color case to be markedly lower than that in the Only $3\omega_0$ case. The total SBS reflectivity drops from $0.50$ (without coupling) to $0.25$ (with two-color coupling), a reduction of approximately $50\%$.}
	\label{fig:R_T_evolution}
\end{figure*}

\begin{figure}[tp]
	\centering
	\includegraphics[width=\columnwidth]{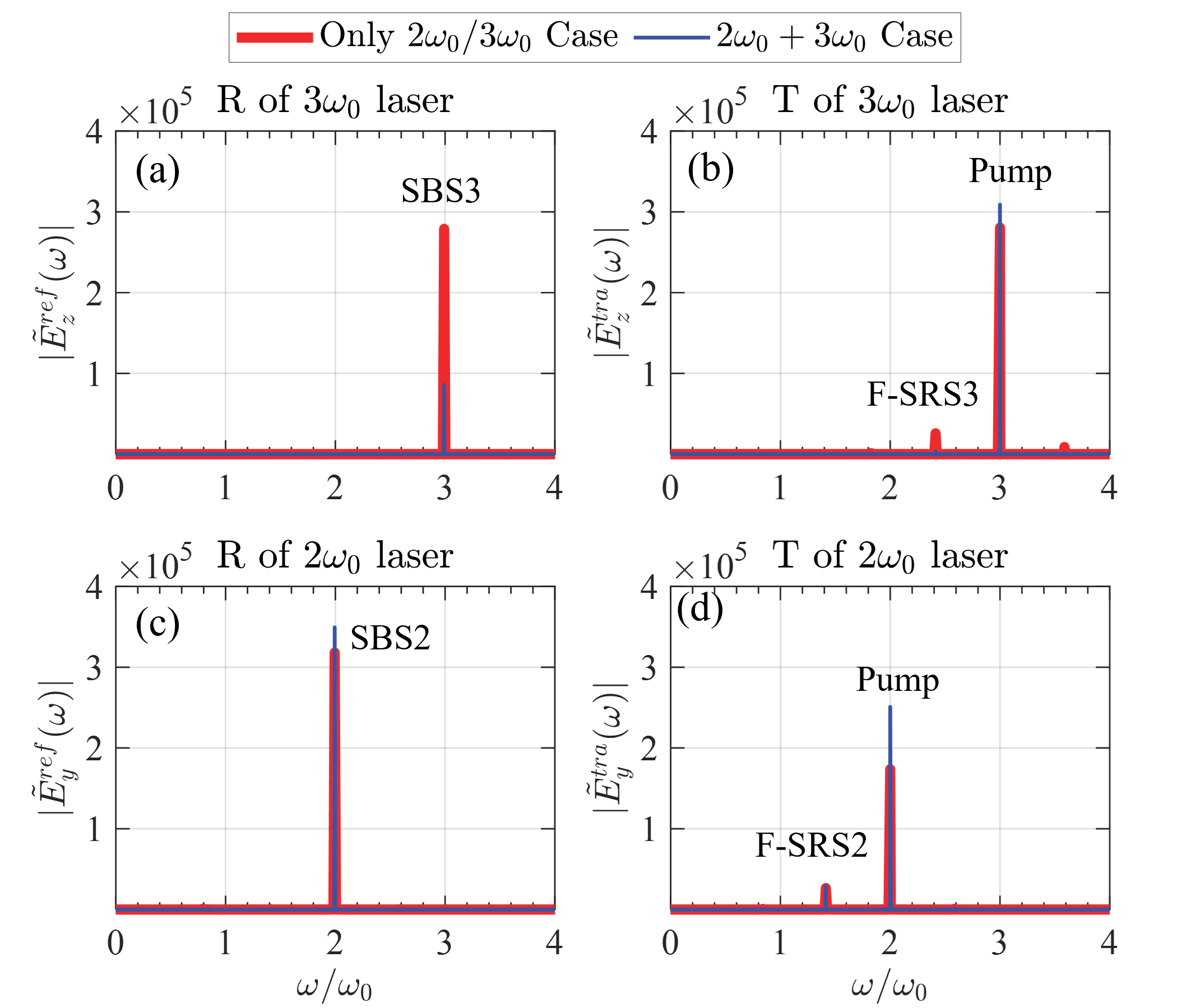}
	\caption{Frequency spectra of the transmitted and reflected light for the three cases. Under the low-density condition ($n_e/n_c^{3\omega_0}=0.038$), the dominant features in the spectra are the SBS and F-SRS components. B-SRS is invisible because its spectral intensity is several orders of magnitude lower than that of SBS, owing to strong Landau damping ($k\lambda_{De}>0.3$).}
	\label{fig:Frequency_spectrum}
\end{figure}

\section{Results}
\label{Sec:Results}
\begin{figure*}[htbp]
	\centering
	\includegraphics[width=0.8\textwidth]{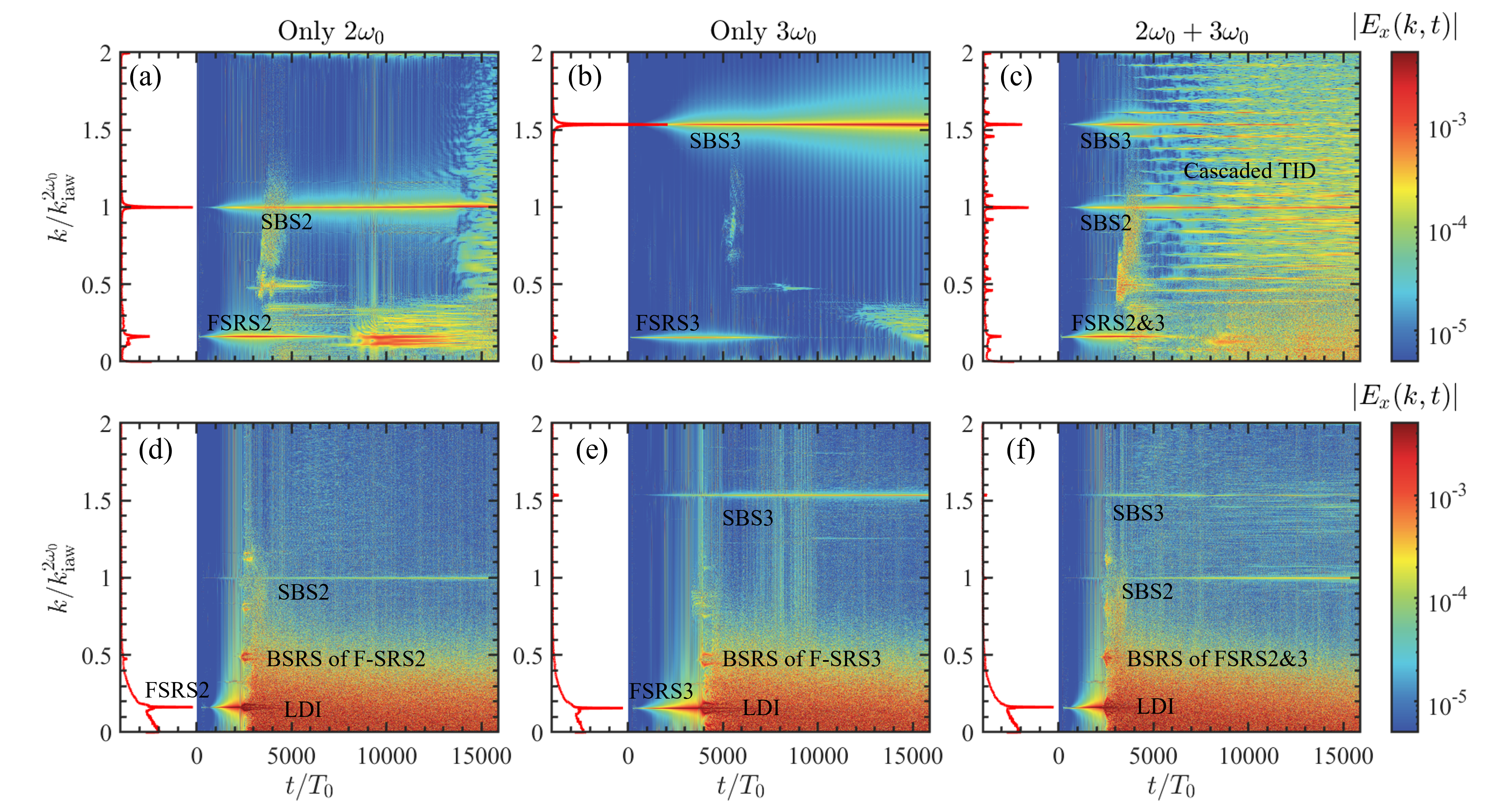}
	\caption{Comparison of the wavenumber spectrum evolution of the $E_x$ field for the Only $2\omega_0$, Only $3\omega_0$, and $2\omega_0+3\omega_0$ cases. The red lines on the left side of each sub-panel are the normalized time-integrated wavenumber spectra. Panels (a--c) and (d--f) use separate normalization units for their time-integrated spectra. Panels (a--c)~are obtained by Fourier transforming the left spatial region ($x\in[200,600]\lambda_0^{3\omega_0}$) and primarily probe the intensity of backward-propagating IAWs excited by SBS. In the two-color case, cascaded TID occurs, reducing the intensities of both SBS2 and SBS3 relative to their monochromatic counterparts.
		Panels (d--f)~are obtained from the right spatial region ($x\in[600,1240]\lambda_0^{3\omega_0}$) and primarily probe the electrostatic waves excited by forward-propagating F-SRS and LDI. The EPWs driven by the $2\omega_0$ and $3\omega_0$ lasers have close wavenumbers, so that in the two-color case, the EPW of the slower-growing F-SRS3 saturates prematurely during its linear growth stage by exploiting the LDI process of the faster-growing F-SRS2.}
	\label{fig:fft_Ex}
\end{figure*}

\begin{figure}[htbp] 
	\centering
	\includegraphics[width=\columnwidth]{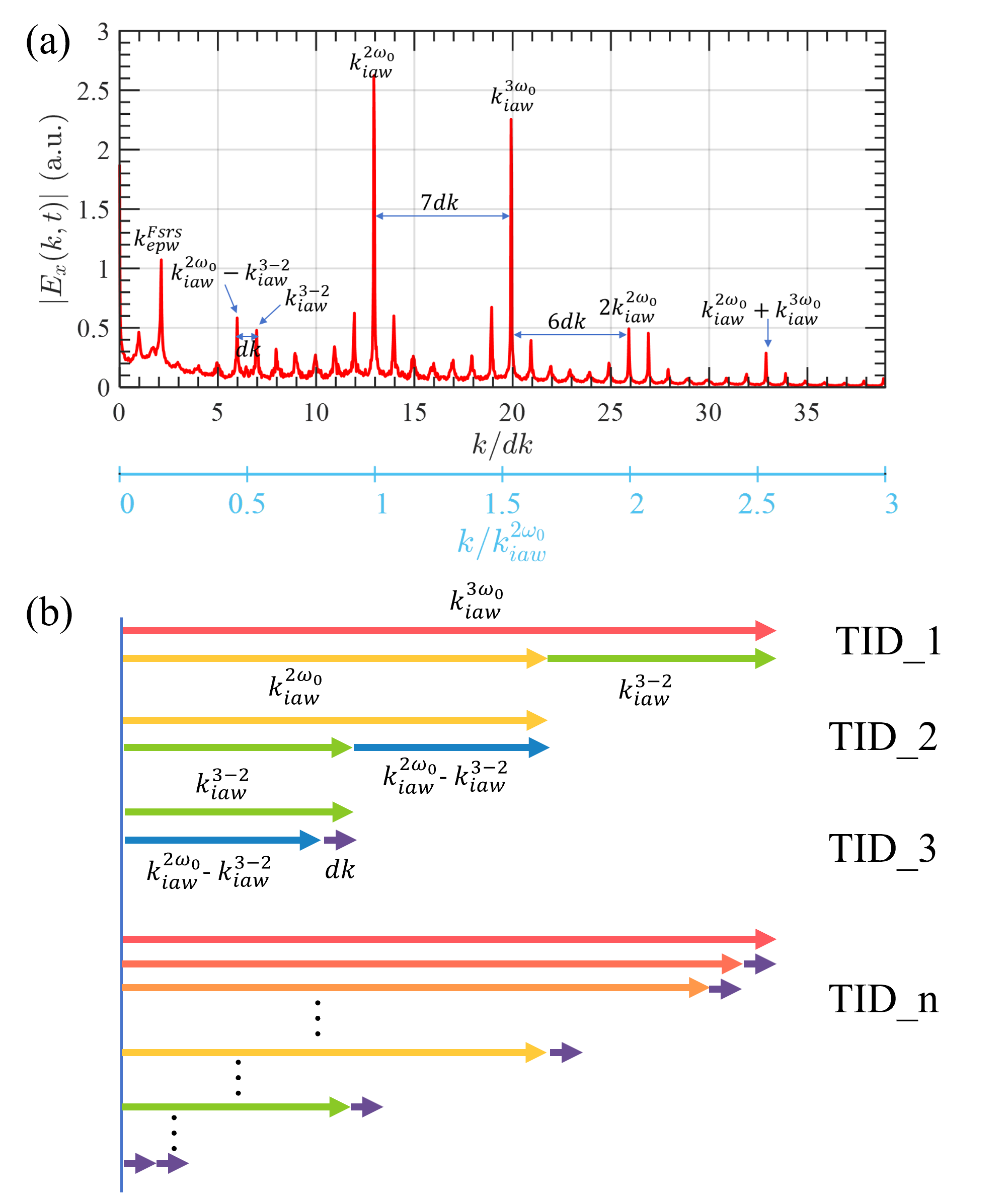} 
	\caption{Schematic of the cascaded TID decay of IAWs under two-color drive. (a)~Zoom in of the time-integrated wavenumber spectrum for the two-color case from Fig.~\ref{fig:fft_Ex}(c). (b)~Illustration of the cascaded TID process. IAW3 first decays, seeded by IAW2, into a new IAW with $k_{\mathrm{iaw}}^{3-2}=k_{\mathrm{iaw}}^{3\omega_0}-k_{\mathrm{iaw}}^{2\omega_0}=0.539\,k_{\mathrm{iaw}}^{2\omega_0}$. This new IAW then induces IAW2 to decay into an IAW with $k_{\mathrm{iaw}}^{2\omega_0}-k_{\mathrm{iaw}}^{3-2}=0.460\,k_{\mathrm{iaw}}^{2\omega_0}$. The difference frequency of the two daughter IAWs gives a minimum wavenumber spacing $dk=2k_{\mathrm{iaw}}^{3-2}-k_{\mathrm{iaw}}^{2\omega_0}\approx k_{\mathrm{iaw}}^{2\omega_0}/13\approx k_{\mathrm{iaw}}^{3\omega_0}/20$, upon which further cascading can occur to generate additional IAWs.}
	\label{fig:Cascaded_TID}
\end{figure}

\subsection{Reflectivity and Transmissivity}
\label{Sec:reflectivity}
From the frequency spectra of the reflected and transmitted light (Fig.~\ref{fig:Frequency_spectrum}), the dominant instabilities are SBS and F-SRS. Under the low-density condition discussed here ($n_e/n_c^{3\omega_0} < 0.05$), the EPW of backward SRS are strongly
Landau-damped ($k\lambda_{\mathrm{De}} > 0.3$; see Fig.~\ref{fig:chap6_CoupingMechanism}(b)) and are therefore
difficult to excite.

Figure~\ref{fig:R_T_evolution} shows the time evolution of the SBS reflectivity, F-SRS transmissivity, and total reflectivity for the three cases.
Here the reflectivity and transmissivity of each color component are defined as $R^j
= I_1^j(x=0)/I_0^j$ for backward-scattered ($k_1^j < 0$) and $T^j = I_1^j(x=L) / I_0^j$ for forward-scattered light ($k_1^j > 0$), and the total reflectivity is $R^{\mathrm{total}} = (I_1^{2\omega_0}(x=0) + I_1^{3\omega_0}(x=0)) /
I_0^{\mathrm{total}}$.
Owing to nonlinear LPI coupling, both SBS2 and SBS3 reflectivities in the two-color case are significantly lower than their monochromatic counterparts. The time-averaged SBS2 reflectivity drops from $0.78$ to $0.66$, the SBS3 reflectivity drops from $0.40$ to $0.12$, and the total reflectivity falls from $0.50$ (without coupling) to $0.25$ (with coupling)—a reduction of approximately $50\%$.
Here, "Without coupling" denotes the total reflectivity of the two monochromatic cases, and "with coupling" that of the two-color co-incident case.
The F-SRS2 transmissivity in the two-color case is close to that of the Only $2\omega_0$ case: it grows exponentially and peaks at $0.36$ around $t/T_0 \simeq 2000$, then decays rapidly as LDI dissipates the EPW energy. In the Only $3\omega_0$ case, the F-SRS3 transmissivity grows until $t/T_0 \simeq 3500$, reaching a peak of approximately $0.08$, and subsequently decays due to LDI. 
In the two-color case, F-SRS2 begins to decay around $t/T_0 \simeq 2000$, just as in the monochromatic (Only $2\omega_0$) case, due to its intrinsic LDI.
At this moment F-SRS3 is still in its linear growth phase; however, it
 is prematurely quenched by the shared LDI process triggered by F-SRS2 (see Section~\ref{Sec:wavenumber} for details), reaching a peak transmissivity of only $0.01$, an order of magnitude lower than in the Only $3\omega_0$
 case.
These results
demonstrate that, under the present conditions, the nonlinear coupling between the two color channels strongly
suppresses both SBS and F-SRS3.

\subsection{Probing the Coupling Mechanism via Electrostatic-Wave Intensity Variation}
\label{Sec:wavenumber}
The intensity of electrostatic waves is closely linked to the LPI strength. 
To reveal the origin of the reduced SBS reflectivity and F-SRS3 transmissivity,  Figs.~\ref{fig:fft_Ex}(a--c) and (d--f) show the wavenumber spectrum evolution of $E_x$ in the left
($x\in[200,600]\lambda_0^{3\omega_0}$) and right ($x\in[600,1240]\lambda_0^{3\omega_0}$) regions of the plasma, where
backward and forward scattering dominate, respectively.

The red lines on the left side of each sub-panel show the time-integrated wavenumber spectra;
Figs.~\ref{fig:fft_Ex} (a--c) share one normalization, and (d--f) share another. The peak positions in these spectra  correspond to the wavenumbers of the IAWs and EPWs excited by SBS, SRS, and LDI, as labeled in the figure. 
A comparison of Figs.~\ref{fig:fft_Ex}(a--c) reveals that in the monochromatic cases, IAW2 and IAW3 without undergoing spontaneous TID decay throughout the entire simulation. In the two-color case, however, the IAWs undergo cascaded decay, producing many IAWs with nearly constant wavenumber spacing, as illustrated in Fig.~\ref{fig:Cascaded_TID}.
Specifically, IAW2, generated by SBS2, seeds the TID decay of IAW3 (generated by SBS3), causing IAW3 to decay into a new IAW with wavenumber $k_{\mathrm{iaw}}^{3-2}=k_{\mathrm{iaw}}^{3\omega_0}-k_{\mathrm{iaw}}^{2\omega_0}=0.539\,k_{\mathrm{iaw}}^{2\omega_0}$. This new IAW further induces IAW2 to decay into an IAW with wavenumber $k_{\mathrm{iaw}}^{2\omega_0}-k_{\mathrm{iaw}}^{3-2}=0.460\,k_{\mathrm{iaw}}^{2\omega_0}$. The difference frequency of the two daughter IAWs produces a mode with wavenumber $dk=2k_{\mathrm{iaw}}^{3-2}-k_{\mathrm{iaw}}^{2\omega_0}=0.079\approx \frac{1}{13}k_{\mathrm{iaw}}^{2\omega_0}\approx \frac{1}{20}k_{\mathrm{iaw}}^{3\omega_0}$. Because the IAW dispersion relation is nearly linear, these daughter IAWs can further cascade to produce additional IAWs, with a minimum spacing of $dk$ between them. Through this cascaded TID process, the energies of IAW2 and IAW3 are strongly reduced relative to the monochromatic cases, thereby lowering the reflectivities of SBS2 and SBS3.

A comparison of Figs.~\ref{fig:fft_Ex}(d--f) reveals that in the monochromatic cases, F-SRS2 and F-SRS3 undergo intense LDI and F-SRS re-scattering at $t/T_0 \approx 2000$ and $t/T_0 \approx 4000$, respectively, causing EPW
 energy decay, wavenumber spectrum broadening, and consequent F-SRS reduction. Moreover, the EPW wavenumbers of F-SRS2 and F-SRS3 are very close. In the two-color case, as detailed in Sec.~\ref{Sec:mechanism} and Fig.~\ref{fig:chap6_CoupingMechanism}, the LDI process of the faster-growing F-SRS2 causes the EPW of F-SRS3 to decay prematurely during its linear growth stage, thereby suppressing F-SRS3 transmissivity.

\subsection{Hot-electron diagnostics}
\label{Sec:hot-electron}
\begin{figure*}[tp]
	\centering
	\includegraphics[width=0.8\textwidth]{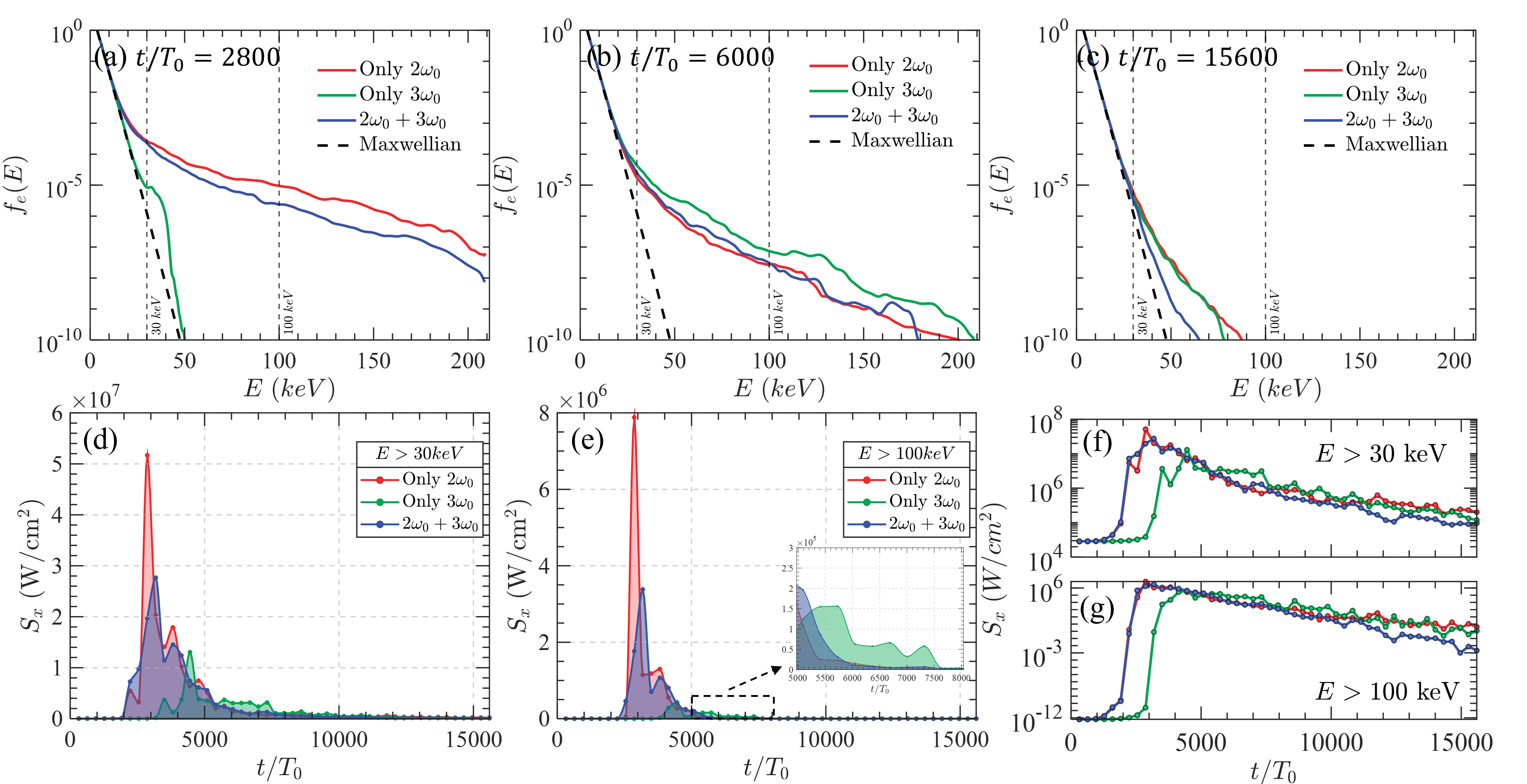}
	\caption{Hot-electron diagnostics. (a--c)~Forward-going ($v_x>0$) electron energy spectra $f_e(p_x)$ at three instants: $t/T_0=2800$, $6000$, and $15600$. The black dashed curves are the initial Maxwellian distribution; the solid curves are the results of the three comparison cases. (d--g)~Time evolution of the forward-going hot-electron energy flux $S_x$, with (d--e) on linear scales for $E>30\;\mathrm{keV}$ and $E>100\;\mathrm{keV}$, and (f--g) on logarithmic scales. 
	The peak values of hot-electron energy fluxes in two-color case for $E>30\;\mathrm{keV}$ and $E>100\;\mathrm{keV}$ are only $\sim 3 \times 10^{7} \mathrm{W/cm^{2}}$ and  $\sim 4\times 10^{6} \,\mathrm{W/cm^{2}}$ , respectively, far below the incident laser flux $\times 10^{15}\, \mathrm{W/cm^{2}}$.}
	\label{fig:Hot_electron_Energy_Flux}
\end{figure*}

Beyond the scattered energy fraction, the hot-electron population is another key factor affecting ICF fusion gain by preheating the fuel. The forward-going electron energy spectra and the temporal evolution of the hot-electron longitudinal energy flux $S_x$ for kinetic energies $E>30\,\mathrm{keV}$ and $E>100\,\mathrm{keV}$ are shown in Fig.~\ref{fig:Hot_electron_Energy_Flux}. The energy flux is defined as
\begin{equation}
	S_x =
	\int_{p_{x0}}^{+\infty} v_x(p_x)\,E(p_x)\,f_e(p_x)\,\mathrm{d}p_x
	\label{eq:hot-flux-px}
\end{equation}
where $p_{x0}>0$ is the cutoff momentum for forward-going electrons, $v_x(p_x)=p_x/m_e\gamma$ is the electron
velocity, $E(p_x)=(\gamma-1)m_ec^2$ is the kinetic energy, and $\gamma \approx \sqrt{1+p_x^2/(m_ec)^2}$.

 The temporal evolution of $S_x$ closely tracks the F-SRS transmissivity (Fig.~\ref{fig:R_T_evolution}(b)), with hot-electron production concentrated in the interval $t/T_0 \in [2000, 7000]$ where F-SRS is active. The
 generation proceeds through a two-stage mechanism. First, rescattering of F-SRS drives EPWs with wavenumber $k \approx 0.5\,k_{\mathrm{iaw}}^{2\omega_0}$ (Fig.~\ref{fig:fft_Ex}), producing a seed population of hot electrons at
 $\sim 30\,\mathrm{keV}$. Second, F-SRS together with the Stokes and anti-Stokes LDI cascade~\cite{Feng_2022_PRE} excites EPWs at higher phase velocities, which trap and accelerate these seed electrons to energies exceeding
 $100\,\mathrm{keV}$. When F-SRS subsequently decays via LDI, the rescattering channel that supplies the low-energy seed population is suppressed. Although LDI persists, the loss of seed electrons prevents further acceleration, and the hot-electron energy spectrum relaxes back to the initial Maxwellian distribution (Fig.~\ref{fig:Hot_electron_Energy_Flux}(a--c)).

The two-color case inherits the dynamics of the dominant F-SRS component in each temporal phase.
For $t/T_0 < 5000$, F-SRS2 dominates and the flux closely matches that of the Only $2\omega_0$ case. For $t/T_0 \in [5000, 8000]$, the shared LDI process suppresses F-SRS3; consequently, the flux falls below that of the Only $3\omega_0$ case.

The EPWs associated with F-SRS2 and F-SRS3 have $k\lambda_{De} \approx 0.065 \ll 1$, corresponding to a phase
velocity $v_p/v_{th} \approx 1/k\lambda_{De} \approx 15$ and electron kinetic energies $E \gg 100\;\mathrm{keV}$.
The electron population near this phase velocity is extremely small. Rescattering supplies the $\sim 30\,\mathrm{keV}$ seed electrons, which then enable the LDI cascade to trap and accelerate particles beyond $100\,\mathrm{keV}$. This seed-dependent gatekeeping restricts the effective hot-electron flux to a narrow temporal window of approximately $10\,\mathrm{ps}$.  
The peak values of the energy-fluxes $S_x$ are $\sim 3 \times
10^{7} \mathrm{W/cm^{2}}$ for $E > 30\, \mathrm{keV}$ and $\sim 4\times 10^{6} \,\mathrm{W/cm^{2}}$ for $E >
100\, \mathrm{keV}$, both negligible relative to the incident laser flux of $1.5\, \times 10^{15}\, \mathrm{W/cm^{2}}$.
These results confirm that, in the low-density regime studied here, the two-color laser drive introduces no significant hot-electron preheat.
These results confirm that the two-color laser drive introduces no significant hot-electron preheat in the low-density regime studied here.

\begin{figure*}[htbp]
	\centering
	\includegraphics[width=0.7\textwidth]{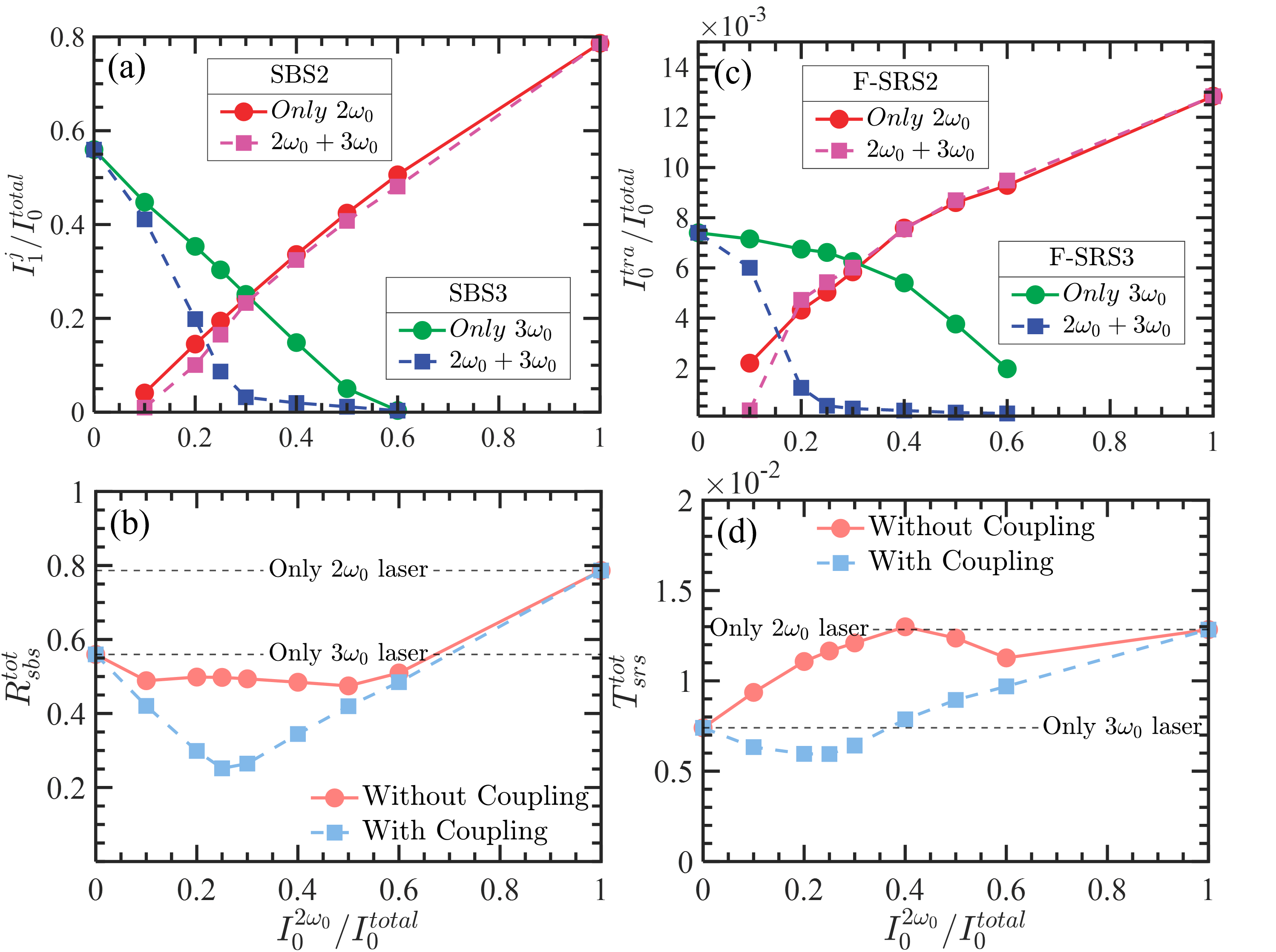}
	\caption{SBS and F-SRS intensities versus the $2\omega_0$ intensity fraction $f = I_0^{2\omega_0}/I_0^{\mathrm{total}}$, where $f = 0$ and $f = 1$ correspond to pure $3\omega_0$ and pure
		$2\omega_0$, respectively. (a) SBS2 and SBS3 scattered light intensities. (b) Total SBS reflectivity for the two-color drive case (``with coupling'') and for the linear superposition of the Only $2\omega_0$ and Only $3\omega_0$ results (``without coupling'').
		The minimum, $R_{sbs}^{\mathrm{total}} \approx 25\%$, occurs at $f \approx 0.25$, roughly $55\%$ below the
		$56\%$ of the pure $3\omega_0$ drive. (c) F-SRS2 and F-SRS3 transmitted light intensities. In the two-color light drive case, shared LDI mechanism suppresses F-SRS3 well below its monochromatic level. (d) Total F-SRS transmissivity.
	}
	\label{fig:Y_vs_I2w0}
\end{figure*}

\subsection{Effect of the \texorpdfstring{$2\omega_0$}{2w0} fraction}
\label{Sec:parameter-scan}
Figure~\ref{fig:Y_vs_I2w0}(a) compares the SBS scattered-light intensities of the $2\omega_0$ and $3\omega_0$ beams as a function of the $2\omega_0$ intensity fraction. As the $2\omega_0$ fraction increases, the SBS2 scattered intensity grows nearly linearly, while the SBS3 scattered intensity gradually decreases. At $I_0^{2\omega_0}/I_0^{\mathrm{total}}\approx 0.23$, the scattered-light intensities of SBS2 and SBS3 are equal. In the $2\omega_0+3\omega_0$ case, the nonlinear coupling between SBS2 and SBS3 leads to lower reflectivities than in the corresponding monochromatic cases, especially SBS3. 

Figure~\ref{fig:Y_vs_I2w0}(b)~compares the total SBS reflectivity as a function of the $2\omega_0$ intensity fraction with and without consideration of the two-color LPI nonlinear coupling. 
The ``without coupling'' curve is the weighted sum of the two monochromatic reflectivities, and the ``with coupling''' curve is the total reflectivity of the two-color case.
At $I_0^{2\omega_0}/I_0^{\mathrm{total}}=0$ (pure $3\omega_0$) and $1$ (pure $2\omega_0$),  where no coupling is possible, the two curves coincide, giving reflectivities of $56\%$ and $78\%$, respectively. When $I_0^{2\omega_0}/I_0^{\mathrm{total}} \gtrsim 0.6$, SBS3 is too weak to develop (insufficient pump energy), its scattered intensity is nearly zero, and the two-color coupling is correspondingly negligible. For $0 \lesssim I_0^{2\omega_0}/I_0^{\mathrm{total}} \lesssim 0.6$, both SBS2 and SBS3 are intense enough to couple, reducing the total reflectivity. At $I_0^{2\omega_0}/I_0^{\mathrm{total}} \approx 0.1$, the IAWs excited by the two-color light shared particle trapping induces a nonlinear frequency shift~\cite{Deji_Liu_2026_NF}, acting together with the TID coupling mechanism to further lower the SBS reflectivity.
Overall, the total SBS reflectivity in the two-color case follows a non-monotonic trend: it first decreases, then increases, reaching a minimum of $R^{\mathrm{total}}\approx25\%$ at $I_0^{2\omega_0}/I_0^{\mathrm{total}} \approx 0.25$—a reduction of $\sim55\%$ relative to the pure-$3\omega_0$ case ($56\%$).

 Figure~\ref{fig:Y_vs_I2w0}(c) compares the F-SRS transmitted-light intensities of the $2\omega_0$ and $3\omega_0$ beams as a function of the $2\omega_0$ intensity fraction, obtained by spectral filtering. Due to the shared LDI mechanism, the F-SRS3 transmissivity in the $2\omega_0+3\omega_0$ case is significantly lower than that of the Only $3\omega_0$ case. The total F-SRS transmissivity in the two-color case (Fig.~\ref{fig:Y_vs_I2w0}(d))
 exhibits a trend similar to that of the total SBS reflectivity: decreasing, then increasing, and reaching a minimum of $6\times 10^{-3}$ at $I_0^{2\omega_0}/I_0^{\mathrm{total}} \approx 0.25$, approximately half the value
 obtained without shared-LDI coupling ($1.2\times 10^{-2}$).

\section{Discussion and conclusion}
\label{Sec:Conclusions}
We show that a large-frequency-separation two-color driver ($2\omega_0+3\omega_0$) can exploit nonlinear coupling to suppress LPI. Shared Langmuir decay instability suppresses F-SRS, whereas cascaded two-ion decay suppresses SBS, together reducing the total reflectivity by approximately 55\% relative to a pure-$3\omega_0$ driver at the same total incident intensity, without generating significant hot-electron preheat.

These results challenge the conventional expectation, based on the linear scaling $I\lambda^2$ of LPI growth rates~\cite{Kruer2019book,Michel_2023_book}, that adding a longer-wavelength component must increase the overall instability level. 
Instead, the mechanisms identified here show that nonlinear cross-color coupling can deplete the waves that drive the primary instabilities more effectively than in the corresponding monochromatic cases. {The total LPI level is therefore governed not by wavelength composition alone, but also by the nonlinear coupling between the two color channels.

From an engineering perspective, the $2\omega_0+3\omega_0$ configuration benefits from the intrinsically  weaker LPI of $3\omega_0$ light, as well as the higher optical-damage threshold and greater frequency-conversion efficiency associated with $2\omega_0$ light.}
The total LPI reflectivity exhibits a U-shaped dependence on the $2\omega_0$ intensity fraction, $f = I_0^{2\omega_0}/I_0^{\mathrm{total}}$, and reaches a minimum at $f\approx0.25$. Thus, only a modest $2\omega_0$ admixture is required for optimal suppression. Future laser systems could, in principle, tune their frequency-conversion chain to provide this color balance [Fig.~\ref{fig:Schematic_Diagram}(b)], making the $2\omega_0$ mixing fraction a practical control parameter for LPI in next-generation high-gain ICF drivers. The present analysis addresses LPI only; optimizing the color balance for an integrated target design will also require consideration of X-ray-drive efficiency, which can be enhanced by two-color irradiation~\cite{Lan_2017_pop}.
  
The roles of multiple ion species, density gradients, multidimensional effects, and alternative wavelength combinations (e.g., $3\omega_0$ combined with shorter-wavelength light or with broadband $2\omega_0$ light) remain to be explored.

\begin{acknowledgments}
This work was supported by the Strategic Priority Research Program of the Chinese Academy of Sciences (Grant No.~XDB1550100), the Fundamental and Interdisciplinary Disciplines Breakthrough Plan of the Ministry of Education of China (No.~JYB2025XDXIM204), the National Key Research and Development Program of China (No.~2025YFF0515103), the National Natural Science Foundation of China (No.~11921006, No.~12605382, and No.~12675316), and the China Postdoctoral Science Foundation (No.~2025M783355).
Qingsong Feng is supported by the Funds of Beijing University of Posts and Telecommunications
(No. BUPT2025KYQD26) and Fundamental Research Funds for the Central Universities:2026 Project Independently Implemented by the School of Physics - Enhancing Autonomy and Service Capabilities (No. 539926010).
Yong Chen is supported by the National Natural Science Foundation of China (Grant Nos.12405277).
Z. Gong acknowledges the HPC Cluster of ITP-CAS for providing computational resources, and the CAS Project for Young Scientists in Basic Research (Grant No.~YSBR-141).
The authors would like to thank Prof. Shan-Gui Zhou for his valuable suggestions on the manuscript.

\end{acknowledgments}


\section*{Data availability}
The data that support the findings of this study are available from the corresponding author upon reasonable request.

\section*{Conflict of interest}
The authors have no conflicts to disclose.

\section*{References}
\bibliographystyle{aipnum4-1}
\bibliography{Kinetic_TID_MRE}

\end{document}